\documentclass{article}
\usepackage{spconf,amsmath,graphicx}
\usepackage{color}

\usepackage{enumitem}
\setlist{nosep, leftmargin=14pt}

\usepackage{mwe} % to get dummy images

\usepackage{booktabs}

\usepackage{eso-pic}
\AddToShipoutPictureFG*{\AtPageUpperLeft{\put(\LenToUnit{0.5\paperwidth},\LenToUnit{-0.45in}){\makebox[0pt]{\footnotesize This work has been submitted to the IEEE for possible publication. Copyright may be transferred without notice, after which this version may no longer be accessible.}}}}

\title{Automated Nucleus-Level Quality Control of Cellpose Segmentations in H\&E Oral Cancer Tissue}
\makeatletter\gdef\@name{{\em Kyle Song$^{\star}$ \qquad Naqib Sad Pathan$^{\star}$ \qquad Mohammad Shifat-E-Rabbi$^{\ddagger}$ \qquad Akshay Murthy$^{\S}$ }\\
      \em Jonathan C. Garneau$^{\S}$ \qquad Daniel Gioeli$^{\P}$ \qquad Gustavo K. Rohde$^{\star \dagger}${}\\}\makeatother
\address{$^{\star}$ Department of Electrical \& Computer Engineering, University of Virginia, Charlottesville, VA, USA \\
         $^{\dagger}$ Department of Biomedical Engineering, University of Virginia, Charlottesville, VA, USA \\
         $^{\ddagger}$ Department of Electrical and Computer Engineering, North South University, Dhaka, Bangladesh \\
         $^{\S}$ Department of Otolaryngology, University of Virginia, Charlottesville, VA, USA \\
         $^{\P}$ Department of Urology, University of Virginia, Charlottesville, VA, USA}
\begin{document}
%\ninept
%
\maketitle
\begin{abstract}
Nuclear morphology measured on routine hematoxylin and eosin (H\&E) slides
carries prognostic information in oral cancer, but reliable large-scale
morphometry depends on accurate nucleus segmentation. Generalist segmenters
such as Cellpose-SAM produce merged, partial, and non-nuclear masks that
require manual review or rule-based filtering. We present an automated
nucleus-level quality-control (QC) method that identifies erroneous
segmentation masks from five complementary views of nuclear appearance, mask
characteristics, and surrounding tissue context in a multi-stream
convolutional neural network. In leave-one-patient-out cross-validation on
14,952 manually labeled masks from four patients, the network reached an AUC
of 0.925 (0.936 when fused with hand-crafted features). On 8,000 masks from
ten further patients, evaluated once under a pre-specified protocol, it
reached an AUC of 0.937, outperformed hand-crafted-feature filtering on all
ten patients, and reduced erroneous segmentation masks among retained nuclei from 21.9\%
to 6.2\% while keeping 77\% of nuclei. Requiring only the image and the mask,
the method can follow existing segmentation pipelines, reduce manual curation
in large-cohort morphometry, and be retrained for other cancers; code and
trained models are publicly available.
\end{abstract}


\section{Introduction}
\label{sec:intro}

Nuclear morphology carries prognostic information in oral cavity squamous
cell carcinoma: nuclear features measured on routine hematoxylin and eosin
(H\&E) slides stratify disease-specific survival~\cite{lu2017oral}, and
quantitative nuclear phenotypes predict nodal disease~\cite{liu2021quantitative}.
These features offer inexpensive, objective risk stratification,
but only if they can be measured reliably across whole slides and large
cohorts. Generalist segmenters such as
Cellpose-SAM~\cite{pachitariu2025cellposesam} enable large-scale nucleus segmentation, yet about one in six masks in our data was erroneous (merged, partial, or non-nuclear), directly distorting size and shape features.

Current pipelines remove these errors by manual correction and expert
pruning~\cite{lacerda2025quantitative}, simple size thresholds with
interactive verification~\cite{grishchenko2025toggle}, outlier flagging on
per-object properties followed by expert review~\cite{gallean2025morphonet},
or manual curation by domain experts~\cite{shifat2025quantifying}.
Such review does not scale to slides containing hundreds of thousands of
nuclei~\cite{wen2017methodology}, limiting large-cohort morphometry. Existing automated segmentation quality-control (QC) methods assess whole scans,
image patches, or entire images (Sec.~\ref{sec:related}); however, reliable
nuclear morphometry requires identifying erroneous masks nucleus by nucleus,
without extensive manual review.

We address this with automated nucleus-level QC. Our contributions are (1)~a method that classifies each Cellpose-SAM mask using five views of nuclear appearance, mask geometry, and tissue context, without modifying the segmenter;
(2) a labeled evaluation set of 22,952 masks from 14 patients, using five defined error types; (3)~leave-one-patient-out cross-validation and a pre-specified
evaluation on ten held-out patients against hand-crafted and rule-based
baselines; and (4)~open-source code and trained
models.

\section{Related Work}
\label{sec:related}

Automated segmentation QC has been studied extensively in radiology,
particularly MRI, where learned models predict per-case quality from the image
and mask~\cite{robinson2018realtime, qiu2023qcresunet}, with some trained on expert quality ratings~\cite{kofler2023deep}. In microscopy, learned methods score cell
instance segmentation per patch~\cite{aharoni2026qanet}, and H\&E segmentation
QC has operated per patch~\cite{wen2017methodology} or per
image~\cite{cosarinsky2026confic}; none identifies erroneous masks of
individual nuclei. Per-object error detection has relied on the segmenter's
internal uncertainty~\cite{rottmann2020prediction} or on outlier flagging
followed by expert review~\cite{gallean2025morphonet}. Closest to our work,
earlier pipelines filtered poorly segmented nuclei and non-nuclear objects with
hand-crafted features and classifiers on fluorescence~\cite{nandy2012automatic}
and Feulgen-stained oral tissue~\cite{baik2014automated}; we adapt this
approach as a baseline. To our knowledge, no prior learned method identifies erroneous masks of individual nuclei in routine H\&E from only the image and the mask, or compares such a method with hand-crafted filtering on held-out patients.

\begin{table*}[!t]
\centering
\caption{Results (mean $\pm$ SD over patients). Left: leave-one-patient-out cross-validation; operating points chosen without test data. Right: ten held-out patients, evaluated once. AUC$_{\neg b}$: excluding boundary-truncated nuclei. --: not reported.}

\label{tab:results}
\setlength{\tabcolsep}{3pt}
\small
\begin{tabular}{lccccccc}
\toprule
 & \multicolumn{5}{c}{Cross-validation (4 patients)} & \multicolumn{2}{c}{Held-out (10 patients)} \\
\cmidrule(lr){2-6}\cmidrule(lr){7-8}
Method & AUC & Rej.\ rec. & Acc.\ rec. & Rej.\ prec. & AUC$_{\neg b}$ & AUC & AUC$_{\neg b}$ \\
\midrule
\multicolumn{8}{l}{\emph{Baselines}} \\
Rules                                & --            & .36$\pm$.01 & .91$\pm$.03 & .44$\pm$.11 & --            & --            & --            \\
RF, shape features                   & .861$\pm$.007 & .72$\pm$.09 & .85$\pm$.06 & .48$\pm$.13 & .867$\pm$.013 & --            & --            \\
RF, shape + stain features           & .913$\pm$.011 & .81$\pm$.06 & .86$\pm$.04 & .51$\pm$.09 & .891$\pm$.010 & .920$\pm$.017 & .886$\pm$.020 \\
RF, shape + stain + texture          & .909$\pm$.011 & .80$\pm$.08 & .86$\pm$.07 & .53$\pm$.11 & .885$\pm$.010 & --            & --            \\
\midrule
\multicolumn{8}{l}{\emph{Proposed}} \\
Five-view CNN (ensemble)             & .925$\pm$.010 & .77$\pm$.14 & .89$\pm$.07 & .60$\pm$.15 & .907$\pm$.009 & .937$\pm$.018 & .912$\pm$.021 \\
Five-view CNN + RF fusion            & \textbf{.936$\pm$.008} & .79$\pm$.11 & .90$\pm$.06 & .61$\pm$.13 & \textbf{.920$\pm$.005} & \textbf{.942$\pm$.015} & \textbf{.918$\pm$.017} \\
\midrule
\multicolumn{8}{l}{\emph{Ablations of the CNN}} \\
Single model (no ensemble)           & .917$\pm$.010 & --          & --          & --          & --            & --            & --            \\
+ mask stream (ensemble)             & .927$\pm$.009 & .77$\pm$.12 & .90$\pm$.05 & .61$\pm$.13 & .910$\pm$.008 & --            & --            \\
$100 \times 100$ input (single)      & .866$\pm$.019 & --          & --          & --          & --            & --            & --            \\
$100 \times 100$ input (ensemble)    & .880$\pm$.019 & .72$\pm$.08 & .86$\pm$.05 & .50$\pm$.08 & .854$\pm$.017 & --            & --            \\
\bottomrule
\end{tabular}
\end{table*}

\section{Data and Labeling}
\label{sec:data}

We used H\&E-stained whole-slide images of oral cavity squamous cell
carcinoma from four patients of a 15-patient pilot study (one slide each),
scanned with a Hamamatsu NanoZoomer S360 at $40\times$ (0.23~$\mu$m/pixel).
Two patients were high-risk (recurrence or distant metastasis within one year
of standard treatment) and two were low-risk (neither within one year). From
each slide, four $4096 \times 4096$-pixel tiles were selected from regions
defined by pathologist annotations (16 tiles in total), covering invasive tumor,
stroma, muscle, and benign squamous mucosa. Pixels outside the annotated region were set
to zero, and nuclei were segmented with Cellpose v4.1.1 using the default
\texttt{cpsam} model and default parameters~\cite{pachitariu2025cellposesam}.

\textbf{Labels.} From each tile, up to 1,000 segmented nuclei were randomly
sampled and labeled \emph{accept} or \emph{reject} by the first author, using
criteria refined with pathologist feedback, in a review interface showing the
views of Sec.~\ref{sec:method}. A mask was rejected if it showed one or more of the
following errors (Fig.~\ref{fig:pipeline}): truncation by the boundary of the
annotated region or the tile (\emph{border}); an outline around non-nuclear
material (\emph{non-nuclear}); a mask boundary that deviates from the visible
nuclear edge, as opposed to genuine irregularity of the nuclear membrane
(\emph{jagged outline}); two or more overlapping nuclei merged into
one mask (\emph{merged nuclei}); or a nucleus only partially segmented,
typically where nuclei overlap (\emph{partial nucleus}).
Of 14,952 development masks, 2,362 (15.8\%; 11.9--20.0\% per patient) were rejected, including 488 truncated at a boundary.

\textbf{Held-out patients.} For an independent evaluation, we used ten further
patients of the same study (five high-risk, five low-risk; the fifteenth lacked annotations in a
compatible format). From each, four tiles were drawn at random from different annotated regions (the four above plus in situ carcinoma and nerve), and 200 masks per tile were randomly sampled
and labeled with the same criteria, giving 8,000 masks, of which 1,755 (21.9\%; 18.1--28.7\% per patient) were rejected, including 528 at a boundary. These patients were not
used for any training, threshold selection, or design decision.

\section{Method}
\label{sec:method}

\begin{figure}[t]
  \centering
  \includegraphics[width=\columnwidth]{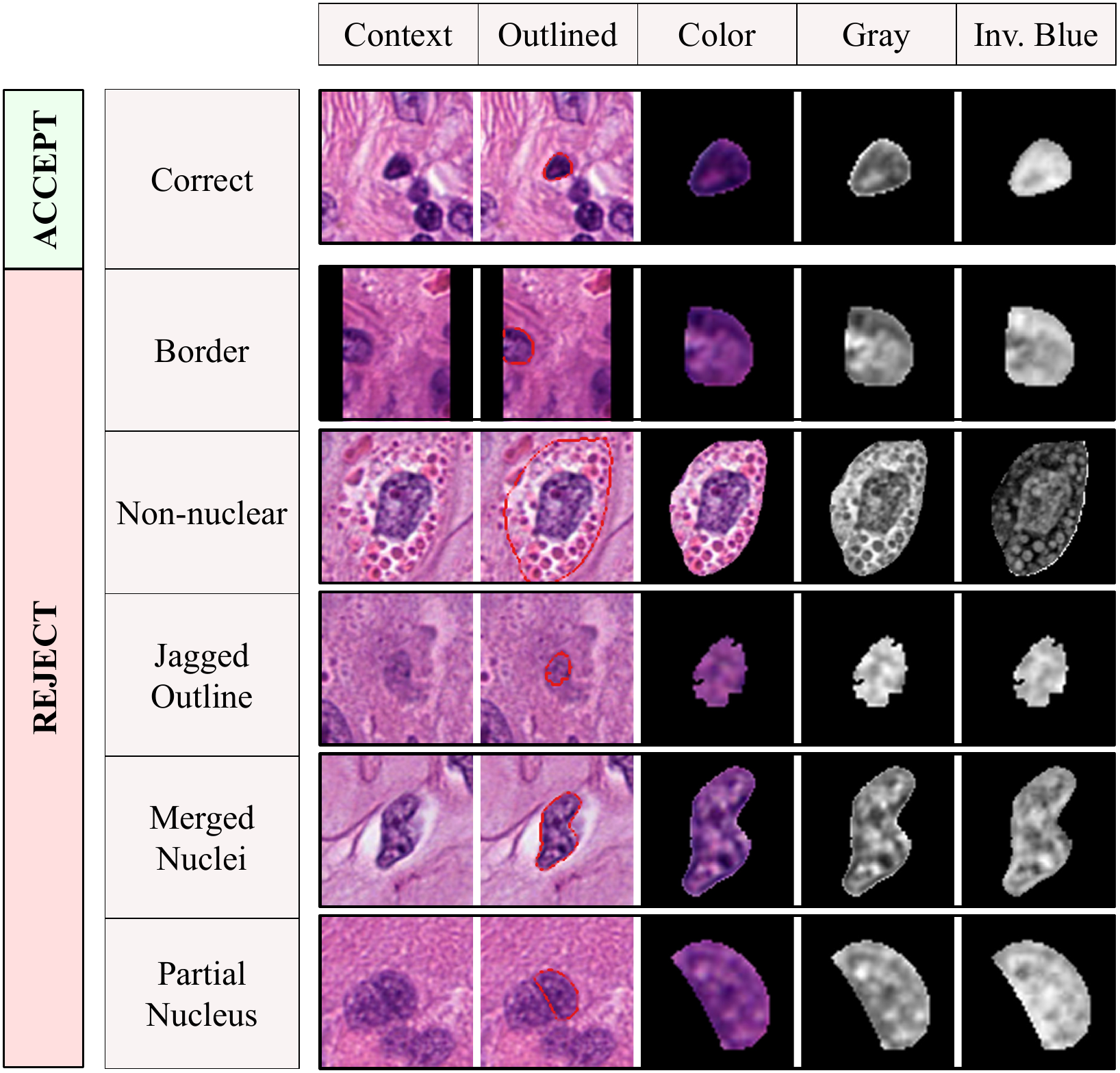}
  \caption{Example Cellpose-SAM masks on H\&E (rows): a correctly segmented
  nucleus and the five rejection types, each shown in the five views given to
  the classifier (columns). Views are cropped and enlarged for display.}
  \label{fig:pipeline}
\end{figure}

\textbf{Views.} Each mask is represented by the five image views the
annotator used when labeling (Fig.~\ref{fig:pipeline}). Three \emph{nucleus
views} contain the mask's pixels at native resolution, zero outside the mask,
centered on a $100 \times 100$ canvas: (1)~the color crop, (2)~a weighted
grayscale version, and (3)~the inverted blue channel, which emphasizes
hematoxylin-stained chromatin (the latter two contrast-stretched). Two
\emph{context views} show a $160 \times 160$ window around the mask centroid, resized to $100 \times 100$: (4) the tissue and (5) the same tissue with the mask boundary in red, revealing truncation, neighboring nuclei, and whether the mask follows the nuclear edge.

\textbf{Architecture.} Each view is resized to $224 \times 224$, the backbone's pretrained resolution, and processed by a separate ImageNet-pretrained EfficientNet-B0~\cite{tan2019efficientnet}, a lightweight backbone for tractable five-stream processing, with the stem and first two stages frozen. Streams do not share weights because the views differ in their statistics. The five 1280-dimensional feature vectors are concatenated and fed to a classification head (fully connected layers of 512 and 128 units with ReLU and dropout of 0.4 and 0.3) that outputs the probability of rejecting the mask.

\textbf{Training.} Models are trained for 15 epochs with Adam (learning rate
$10^{-4}$, halved every 5 epochs, batch size 32) using cross-entropy weighted
by the inverse class frequency of the training set. Augmentation consists of
random horizontal and vertical flips, rotations of up to $30^\circ$, and
brightness and contrast jitter of 0.2, applied identically to all views of a
nucleus. The final-epoch weights are used. The input size was changed from
$100 \times 100$ to $224 \times 224$ after an initial run under the same
protocol (both reported in Table~\ref{tab:results}); no other architecture
choice or hyperparameter was tuned.

\textbf{Ensemble and fusion.} We train three models with different random
seeds and average their predicted
probabilities~\cite{lakshminarayanan2017simple}. Optionally, the ensemble's
probability is averaged with that of a random forest on hand-crafted features
(Sec.~\ref{sec:setup}).

\section{Experimental Setup}
\label{sec:setup}

\textbf{Evaluation protocol.} We use leave-one-patient-out cross-validation,
so that every result reflects performance on an unseen patient. In each of
the four folds, all tiles of one patient form the test set; from each
remaining patient, one tile is held out for validation, and the other nine
tiles are used for training. For the learned methods, the validation tiles
serve only to choose the decision threshold, maximizing Youden's J (reject
recall + accept recall $- 1$)~\cite{youden1950index}. We report the area under the ROC curve (AUC), reject and accept recall,
reject precision (mean $\pm$ SD over folds), the fraction of erroneous masks
among retained nuclei and of nuclei retained, and AUC excluding the
easier boundary-truncated nuclei.

\textbf{Held-out evaluation.} The model configuration, threshold rule, and
endpoints were fixed before the held-out patients were labeled. Three CNNs
were trained on all 16 development tiles with the settings and seeds above,
and the random forest on all development masks; each method's threshold was
the mean of its four cross-validation thresholds. These were applied once to
the held-out patients. Primary endpoints were computed per patient ($n=10$):
the CNN's AUC (mean with $t$-based 95\% CI), the CNN--random forest AUC
difference ($t$-based CI and exact Wilcoxon signed-rank test), and the
fraction of erroneous masks among retained nuclei.

\textbf{Baselines.} All baselines use the same folds. Their features are
computed from the full-resolution tile and Cellpose-SAM mask rather than the image
views. (a)~\emph{Rules}: a mask is rejected if its area falls outside
$[a_{\min}, a_{\max}]$, its solidity is below $s$, or it lies within $e$
pixels of the tile edge; cutoffs are chosen by grid search to maximize
Youden's J on the training and validation tiles. (b)~\emph{Hand-crafted features + random forest}, adapted
from~\cite{nandy2012automatic, baik2014automated}: ten shape features (e.g.,
area, circularity, solidity, eccentricity, and distance to the tile edge) and
eight stain features after color
deconvolution~\cite{ruifrok2001quantification} (e.g., hematoxylin intensity
inside the mask and in a 5-pixel ring around it, and their contrast). The
random forest~\cite{breiman2001random} uses 500 trees (minimum leaf size 2)
with class weights balanced per bootstrap sample; we also report a shape-only
variant. As a robustness check, we add twelve Haralick texture features (six
co-occurrence statistics at 1 and 2 pixels) of the hematoxylin channel inside
the mask.

\section{Results}
\label{sec:results}

\textbf{Held-out patients.} On the ten held-out patients, the CNN reached an
AUC of 0.937 (95\% CI 0.924--0.950; range 0.905--0.961), exceeding the random
forest (0.920) on all ten patients (mean difference 0.017, 95\% CI
0.009--0.025; Wilcoxon $p=0.002$), with higher PR-AUC on all ten (0.857 vs.\ 0.819). Excluding boundary-truncated masks, which were twice as common as in development (6.6\% vs.\ 3.3\%), its AUC was 0.912 (0.907 in cross-validation). At the fixed threshold, it reduced the fraction of erroneous masks
among retained nuclei from 21.9\% to 6.2\%, in every patient, while retaining
77\% of nuclei; fusion reached an AUC of 0.942. By tissue region, segmentation errors were more frequent in tumor (invasive
and in situ carcinoma; 24\% vs.\ 20\% elsewhere), where the CNN also flagged
more correctly segmented nuclei (11\% vs.\ 6\%) while missing fewer errors
(19\% vs.\ 24\%; AUC 0.930 vs.\ 0.939).

\textbf{Effect on retained nuclei.} In cross-validation, the CNN reduced the fraction of erroneous masks among retained nuclei from 15.8\% to 4.5\% $\pm$ 3.0\% (mean over folds), a 3.5-fold reduction while retaining 79\% of nuclei, consistent with the held-out results (3.5-fold, 77\% retained).

\textbf{Effect on morphometry.} Without QC, erroneous masks
inflated mean nuclear area by 2.9\% and 6.8\% in the two patients
with the most errors and lowered mean solidity in all four. QC
reduced the mean absolute deviation from correctly segmented nuclei
from 2.5\% to 0.7\% for area and from 0.48\% to 0.20\% for solidity
(closer in all four patients), whereas the rules increased the area
deviation to 6.9\%. In the two patients with few errors, QC slightly
over-corrected shape features by also removing some irregular but
correct nuclei.

\textbf{Comparison with baselines.} In cross-validation, the CNN (AUC
0.925 $\pm$ 0.010; Table~\ref{tab:results}) exceeded the strongest baseline,
the random forest on shape and stain features (0.913), on all four patients
(mean difference 0.012, 95\% CI 0.006--0.018; fixed-effect combination of
per-patient DeLong tests~\cite{delong1988comparing}, $p<0.001$); the advantage
persisted after excluding boundary-truncated nuclei (0.907 vs.\ 0.891). Simple rules detected only 36\% of rejected masks,
and area alone was uninformative (AUC 0.49), whereas solidity was the most
informative single feature (AUC 0.76). Fusion raised the AUC to 0.936,
significantly improving on both components for every patient ($p<0.05$).

\textbf{Ablations.} Ensembling three models improved the AUC from 0.917
(single models) to 0.925, and a sixth stream receiving the binary nucleus mask
gave no meaningful gain (0.927). Feeding the views at $100 \times 100$ instead of $224 \times 224$ lowered the AUC to
0.880, below the random forest for every patient; fusion then reached only
0.913.

\section{Discussion and Conclusion}
\label{sec:discussion}

Automated QC can stand in for much of the manual review that precedes nuclear morphometry and can follow an existing Cellpose-SAM pipeline unchanged. Learned and hand-crafted features
are complementary: the features quantify mask geometry and stain contrast at
full resolution, whereas the CNN learns mask--image agreement from the views;
fusion adds a modest gain, and the random forest alone is an interpretable,
GPU-free option. The threshold balances nucleus retention against error removal
(reject precision 0.60 at our balanced threshold).

\textbf{Limitations.} Our data come from 14 patients of a single institution;
consistent gains on ten held-out patients support transfer to unseen patients
within it, but not yet across institutions, scanners, stains, tissues, or
segmenters. Labels were made by a single non-pathologist annotator; blind re-annotation of an error-enriched sample of 150 held-out masks by the same annotator gave Cohen's $\kappa=0.84$, with disagreements confined to borderline masks. A single threshold behaved differently across patients (reject recall 0.58--0.92 in cross-validation) and tissue regions: correctly segmented nuclei were flagged about twice as often in tumor as elsewhere (11\% vs.\ 6\%), which may under-represent pleomorphic tumor nuclei, so per-site or per-region calibration may be needed. Finally, rejected masks are discarded rather than
corrected, which may under-represent nuclei that are hard to segment, such as
those in crowded regions; measuring the effect of QC on prognostic
models is left to future work.

\textbf{Conclusion.} Nucleus-level QC addresses a key bottleneck between
generalist segmentation and large-cohort nuclear morphometry: on ten
independent patients, a single pre-specified model removed most erroneous
masks without manual review, a step toward evaluating nuclear features as
prognostic markers in oral cancer. Because it needs only the image and the
mask, and no hand-designed rules, the approach can be retrained for other
tissues, stains, and cancer types; code and trained models are
available at \texttt{github.com/ksong45/nucleus-qc}.

\section{Compliance with ethical standards}
\label{sec:ethics}
Tissue was obtained from the University of Virginia Biorepository and Tissue Research Facility. Institutional review board approval (IRB-HSR \#303161) was obtained for this study.

\section{Acknowledgments}
\label{sec:acknowledgments}
The authors thank Dr.~Eyas Alzayadneh (Department of Pathology, University of Virginia) for feedback on the labeling criteria. This work was supported by Biorepository and Tissue Research Facility which is supported by the University of Virginia School of Medicine, Research Resource Identifiers (RRID): SCR\_022971. This work was also funded in part by NIH awards GM130825 and CA274499. The authors have no relevant financial or non-financial interests to disclose.

\bibliographystyle{IEEEbib}
\bibliography{refs}

\end{document}